\documentclass[aps,twocolumn,superscriptaddress, amsmath]{revtex4-2}
\usepackage{graphicx}
\usepackage{dcolumn}
\usepackage{bm}
\usepackage{xcolor}

\IfFileExists{sn-jnl.cls}%
{\documentclass[sn-mathphys-num,pdflatex]{sn-jnl}}%

\usepackage[T1]{fontenc}
\usepackage[utf8]{inputenc}
\usepackage{amsmath}
\usepackage{amssymb}
\usepackage{amsfonts}
\usepackage{bm}
\usepackage{graphicx}
\usepackage{lmodern}

\newcommand{\Av}{\operatorname{Av}}

\begin{document}
	
	\preprint{APS/123-QED}


\title{Optimal RF Magnetometry at the Rabi Frequency via Synchronized Oscillations of Doubly-Dressed Solid-State Defect Spins}

\author{Santosh \surname{Ghimire}}
\affiliation{Quantum Magnetic Sensing Group, Korea Research Institute of Standards and Science, Daejeon 34113, Republic of Korea}
\author{Seong-Joo \surname{Lee}}
\affiliation{Quantum Magnetic Sensing Group, Korea Research Institute of Standards and Science, Daejeon 34113, Republic of Korea}
\author{Seung Hwan \surname{Do}}
\affiliation{Quantum Magnetic Sensing Group, Korea Research Institute of Standards and Science, Daejeon 34113, Republic of Korea}
\author{ A.P. \surname{Saiko}}
\affiliation{Scientific-Practical Material Research Centre, Belarus National Academy of Sciences, 19 P. Brovka str., Minsk 220072, Belarus}
\author{Ryhor \surname{Fedaruk}}
\affiliation{Institute of Molecular Physics, Polish Academy of Sciences, Smoluchowski Str. 17, 60-179 Poznan, Poland}
\author{S.A. \surname{Markevich}}
\affiliation{Scientific-Practical Material Research Centre, Belarus National Academy of Sciences, 19 P. Brovka str., Minsk 220072, Belarus}
\author{Kiwoong \surname{Kim}}
\affiliation{Department of Physics, Chungbuk National University, Cheongju, Chungbuk 28644, Republic of Korea}
\author{Jeong Hyun \surname{Shim}}
\email{jhshim@kriss.re.kr}
\affiliation{Quantum Magnetic Sensing Group, Korea Research Institute of Standards and Science, Daejeon 34113, Republic of Korea}
\affiliation{Department of Applied Measurement Science, University of Science and Technology, Daejeon 34113, Republic of Korea}
	
\date{\today}
	\begin{abstract}
Pulsed dynamical decoupling  schemes employ the stroboscopic manipulations of spins to
detect radio-frequency (RF) magnetic fields. However, the detection band is often limited by the
amplitude of the driving field, i.e. the Rabi frequency. Using nitrogen-vacancy (NV) centers in diamond,
we demonstrate a continuous dynamical decoupling method that achieves optimal performance at the Rabi frequency. The driving microwave field and a target RF field are simultaneously applied without spin-flip pulses or amplitude modulation. The NV spins exhibit a coherent oscillation synchronized with the target RF field, resulting in a significantly prolonged coherence time. For out-of-phase RF fields, we observed an amplitude-modulated oscillation consistent with the Mollow triplet structure within the representation of doubly dressed states. Our theoretical analysis predicts a $\pi$-periodic phase response in the amplitude modulation, which is confirmed experimentally. This phase-dependent amplitude modulation allows us to implement synchronized readout, where the interrogation time is extended beyond the coherence time, with optimal sensitivity at the Rabi frequency.
	\end{abstract}

	\maketitle

\begin{figure*}[t]
	\includegraphics[width=\textwidth]{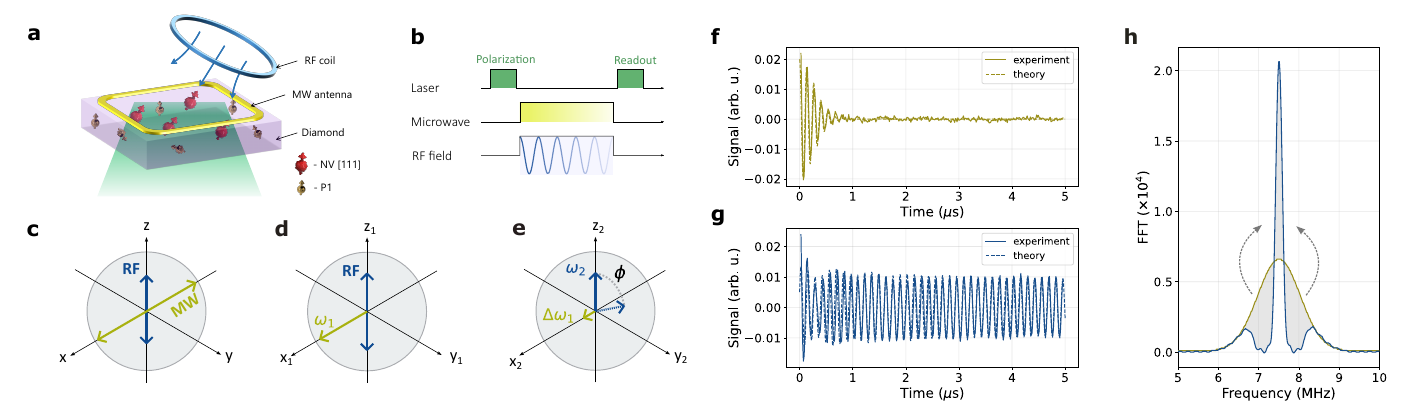}
	\caption{(a) Schematic of the experimental setup for RF magnetic-field sensing using an ensemble of nitrogen-vacancy (NV) centers in diamond. (b) Pulse sequence consisting of optical spin initialization, simultaneous MW and RF excitation during the sensing interval, and optical fluorescence readout. (c) Representation of the spin-driving fields in the laboratory frame (x,y,z), with the static magnetic field and RF field aligned along the z-axis and the MW field applied transversely. (d) First rotating frame ($x_1,y_1,z_1$), in which the resonant MW field produces a static effective field along $x_1$, while the longitudinal RF field oscillates along $z_1$. (e) Second rotating frame ($x_2,y_2,z_2$), in which the co-rotating RF component generates a static effective field in the ($y_2–z_2$) plane, with its orientation determined by the initial RF phase ($\phi$). (f) Experimentally measured Rabi oscillations without RF excitation, together with the theoretical prediction. (g) Long-lived synchronized spin oscillations observed under simultaneous mw and resonant RF driving, demonstrating suppression of ensemble dephasing. (h) FFT spectra of the oscillations with and without RF excitation, highlighting the sharp spectral response at the resonant RF frequency.
 \label{fig1}}
\end{figure*}

\section*{Introduction}

Solid-state defect spins serve as a versatile platform for quantum sensing \cite{Degen2017,Abe2018}, with applications in magnetometry, thermometry, and electrometry \cite{Taylor2008,Balasubramanian2008,Schirhagl2014,Rondin2014,Kucsko2013,Toyli2013,Wang2015,Dolde2011,Chen2017}. In particular, nitrogen-vacancy (NV) centers in diamond enable highly sensitive detection of both static and time-varying magnetic fields. Static-field magnetometry primarily employs continuous optical excitation and microwave (MW) irradiation to measure field-dependent shifts in optically detected magnetic resonance (ODMR) frequencies. Oscillating magnetic fields, by contrast, can be detected using pulsed dynamical decoupling (PDD). Such protocols have been widely used to detect weak magnetic signals from nuclear spin precession in nanoscale and microscale sample volumes\cite{Aslam2017, Glenn2018, Bucher2019, Smits2019, Abendroth2022}. Their useful detection range, however, is constrained by 
the available MW driving strength. 
At high frequencies, finite pulse durations become comparable to the target-field period, degrading the sensing response\cite{Ishikawa2018, Ghimire2023}. Consequently, efficient PDD-based detection typically operates at frequencies well below the Rabi frequency. 

Continuous dynamical decoupling (CDD) offers a complementary approach to PDD-based RF magnetometry. Representative protocols include spin locking\cite{Loretz2013, Hermann2024} and concatenated continuous dynamical decoupling (CCDD) \cite{Cai2012, Wang2020, Ramsay2023, Patrickson2024, Patrickson2025, Kitamura2026}. Continuous MW driving creates dressed states with controllable energy splittings, allowing target fields to be detected through resonant transitions. Continuous driving can also prolong the relevant dressed-state lifetimes and support longer sensing intervals\cite{Greenberg2005, Greenberg2007, Saiko2008, Patrickson2024}. Spectral resolution can be further improved using quantum heterodyne detection\cite{Boss2017, Schmitt2017, Patrickson2025} or synchronized, also termed sequential, readout (SR)\cite{Glenn2018, Bucher2019, Smits2019, Hermann2024}. These approaches repeatedly apply a sensing sequence followed by optical readout and reinitialization, with the timing referenced to an external clock. When the measured signal depends on the initial phase of the target field, successive measurements can track its phase evolution over a total observation time exceeding the spin coherence time. This principle has been implemented using spin-lock-based sensing\cite{Hermann2024} and phase-sensitive CCDD protocols\cite{Patrickson2025}, combining extended frequency coverage with high spectral resolution. These developments motivate investigating phase-sensitive readout under a different driving configuration, in which the target RF field itself supplies the second dressing interaction, without spin-flip pulses or modulation of the MW drive.


In this work, we demonstrate an RF magnetometry protocol using an ensemble of NV centers in diamond that achieves optimal sensitivity when the target RF frequency matches the Rabi frequency. Building on synchronized spin oscillation phenomena under double dressing\cite{Saiko2008, Rohr2014}, we simultaneously apply a continuous MW drive and a longitudinal target RF field. The protocol detects the RF magnetic-field component along the NV axis and accesses frequencies where conventional PDD becomes inefficient. The RF-induced dressing suppresses ensemble dephasing caused by MW-amplitude inhomogeneity, prolonging the oscillation lifetime without modulation of the MW drive. We observe a gradual transition from ordinary Rabi oscillations to long-lived synchronized oscillations, together with phase-dependent modulation of their amplitude. Our analytical model explains these dynamics 
In particular, it predicts a doubled phase dependence, which we confirm experimentally. Exploiting this dependence, we implement synchronized readout for sensitive RF detection near the Rabi frequency with spectral resolution beyond the limit imposed by the spin coherence time.

\section*{Results and Discussion}

\subsection*{Doubly dressed state model}

We investigate the dynamics of a NV spin subjected to a bichromatic driving field comprising a transverse MW and longitudinal RF in the presence of a static field along the NV axis, defined the laboratory $z$ axis (Fig. 1(a)). We describe the NV spin as an effective two-level system with $|0\rangle$ and $|1\rangle$. Its Hamiltonian ($\hbar=1$) is $\mathcal{H}=\mathcal{H}_{0} +\mathcal{H}_{\mathrm{mw}} (t)+\mathcal{H}_{\mathrm{rf}} (t)$, where $\mathcal{H}_{0} =\omega _{0} S_{z} $, $\mathcal{H}_{\mathrm{mw}} \left(t\right)=2\omega _{1} S_{x}\cos (\omega _{\mathrm{mw}} t)$ and $\mathcal{H}_{\mathrm{rf}} (t)=2\omega _{2} S_{z} \cos (\omega _{\mathrm{rf}} t+\phi )$. Here, $S_x$, $S_y$, and $S_z$ are spin-1/2 operators, and the resonance frequency $\omega_0$ includes the zero-field splitting and the static-field-induced shift. $\omega_{\mathrm{mw}}$ and $ \omega_{\mathrm{rf}}$, and $2 \omega_1$ and $2 \omega_2$ are the respective frequencies and intensities of the MW and RF fields, and $\phi$ denotes the RF phase at the beginning of the sensing period. 
\begin{figure*}[t]
	\includegraphics[width=\textwidth]{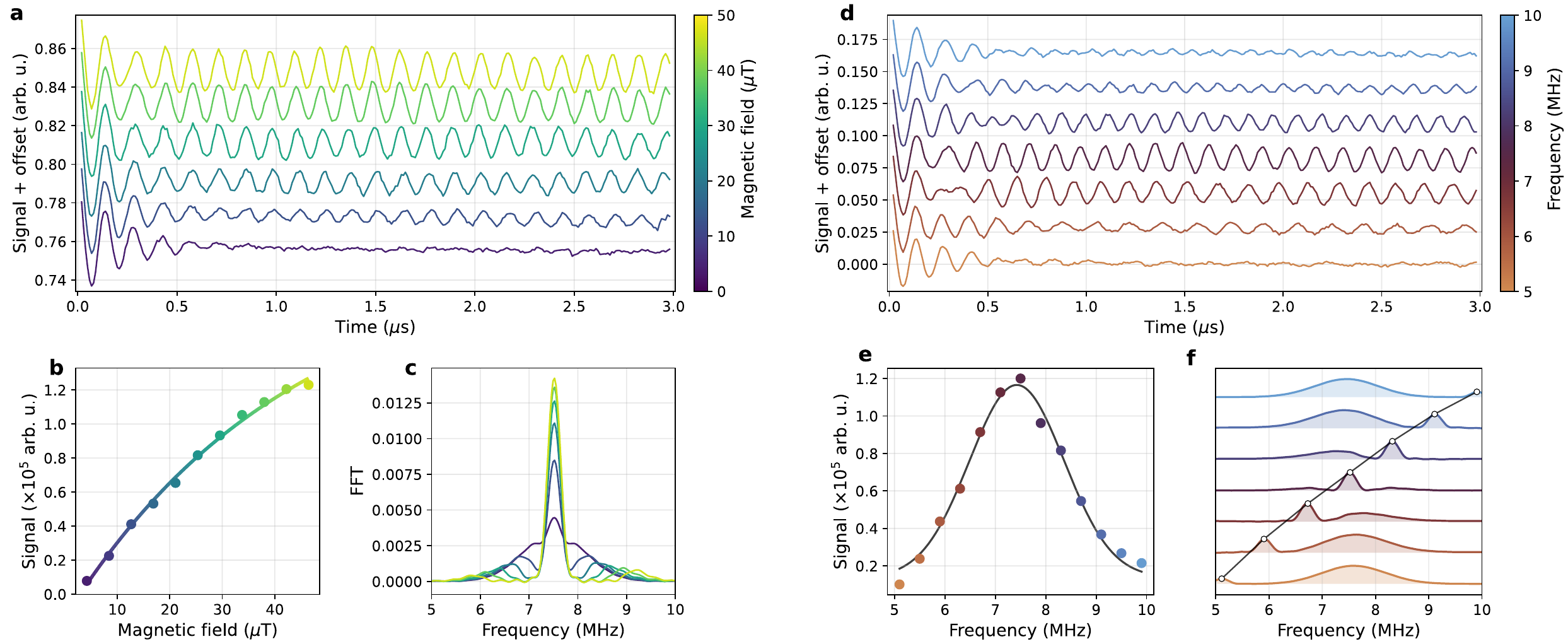}
	\caption{RF-amplitude and frequency dependence of synchronized spin oscillations in the doubly dressed NV spin ensemble. (a) Time-domain spin oscillations measured at different amplitudes of the RF field, with the frequency fixed at 7.5 MHz. The traces are vertically offset for clarity. (b) Amplitude of the synchronized oscillation signal as a function of RF field amplitude, showing an increasing response with RF field strength. (c) Corresponding FFT spectra obtained at different RF amplitudes. (d) Time-domain spin oscillations measured at different RF frequencies while maintaining a constant RF amplitude (42.2 $\mu$T). The traces are vertically offset for clarity. (e) Extracted oscillation amplitude as a function of RF frequency, showing a maximum response near the Rabi resonance at 7.5 MHz. (f) Corresponding FFT spectra illustrating the frequency-dependent spectral response and the strongest synchronized oscillations near the Rabi resonance.	
		\label{fig2}}
\end{figure*}
To model the ensemble, we assume that spatial inhomogeneity arises only from the MW amplitude, such that the local Rabi frequency is $\omega_1 = \overline{\omega}_1 + \Delta \omega_1$, where $\overline{\omega}_1$ is the ensemble mean and $\Delta \omega_1$ is the local deviation. The MW field is resonant with the NV spins, $\omega_{\mathrm{mw}} = \omega_0$, and the RF frequency is matched to the mean Rabi frequency, $\omega_{\mathrm{rf}} = \overline{\omega}_1$. The amplitude and phase are considered uniform across the ensemble.

The dynamics of the spins can be visualized using two successive rotating frames. In the first frame, rotating about the laboratory $z$ axis at $\omega_{\mathrm{mw}}$  (Fig.\ref{fig1}(d)), the MW field produces a static effective field along $x_1$, while the longitudinal RF field oscillates along $z_1$. We then transform to a second frame rotating about $x_1$ at $\omega_{\mathrm{rf}}$ (Fig. 1(e)). The rotating-wave approximation (RWA) renders the co-rotating component of the RF field static. For $\phi=0$, the effective Hamiltonian in this frame is
\begin{equation}
\mathcal{H}_{\mathrm{eff}} = \Delta \omega_1 S_{x_2} + \omega_2 S_{z_2}.
\end{equation}
Here, we neglect counter-rotating corrections, such as the RF-induced Bloch–Siegert shift. In the absence of the RF field, the spins precess about $x_2$ at their respective detunings $\Delta \omega_1$. In the presence of the RF field, they instead precess about the effective field, whose magnitude is given by
\begin{equation}
\epsilon = \sqrt{{\omega_2}^2 + {\Delta \omega_1}^2}. \label{epsilon}
\end{equation}
The spin component parallel to the effective field does not precess in the second rotating frame. However, transforming this component back to the first rotating frame produces an oscillatory signal exactly at $\omega_{\mathrm{rf}}$. This is the primary origin of the synchronized oscillation. A stronger oscillation will be observed as $\omega_2$ is larger making the more spin aligned to $z_2$ axis. In contrast, the perpendicular component precesses at $\epsilon$, which translates into a modulation of the $\omega_{\mathrm{rf}}$ signal in the first rotating frame. A nonzero RF phase $\phi$ produces a similar effect because the RF field rotates within the $y_2$–$z_2$ plane (Fig.\ref{fig1}(e)). 

We mathematically describe the dissipative dynamics using the Liouville equation for the density matrix\cite{Saiko2014,Saiko2018}. The quantity relevant to the optical readout is proportional to the population difference, $w(t)$ $= \frac{1}{2} \left({\left\langle 1 \right|} \rho _{\mathrm{rot}} (t){\left| 1 \right\rangle} -{\left\langle 0 \right|} \rho _{\mathrm{rot}} (t){\left| 0 \right\rangle} \right)$, where $\rho_{\mathrm{rot}}$ is the density matrix in the first rotating frame. Fast oscillations such as $e^{\pm i k\omega _{\mathrm{rf}} t}$ ($k=1,2,...$), in the Hamiltonian can be eliminated. $w(t)$  can approximately be written as
\begin{eqnarray} 
	w(t) &=&\frac{1}{2} \cos\phi \cos (\omega _{\mathrm{rf}} t+\phi )e^{-\Gamma _{\parallel} t}  \nonumber \\
                & +&\frac{1}{2} \sin\phi \sin(\omega _{\mathrm{rf}}t +\phi) \cos(\epsilon t) e^{-\Gamma_{\perp} t},\label{w(t)}
\end{eqnarray}
where $\Gamma _{||} $ and $\Gamma _{\bot } $ are the dressed relaxation rates in the presence of the bichromatic field. 
For $T_1 \gg T_2$,  the $\Gamma _{\parallel}$ and $\Gamma_{\perp}$ become as $(2T_2)^{-1}$ and $(4T_2/3)^{-1}$, respectively. Suppression of MW-inhomogeneity-induced dephasing allows the central oscillation to approach the extended decay time $1/\Gamma _{\parallel}$.

The expression for $w(t)$ contains a central component at $\omega_{\mathrm{rf}}$ and two sidebands at $\omega_{\mathrm{rf}} \pm \epsilon$, forming a Mollow-triplet-like structure in doubly dressed states \cite{Saiko2014,Saiko2010}. The side bands are created as a result of the modulation of amplitude by $\cos(\epsilon t)$. The degree of the modulation explicitly depends on the RF phase. As shown in Fig. 1 (e), the phase-dependent amplitude modulation is related with the rotation of the effective field in the second rotating frame. For a spin ensemble, the measured signal is obtained by averaging over the distribution of $\Delta \omega_1$. Because the sideband frequencies depend on $\epsilon$, their contributions acquire different phases across the ensemble and can decay faster than predicted by $\Gamma _{\bot } $. The central component does not undergo this frequency-dispersion-induced dephasing because its frequency remains $\omega_{\mathrm{rf}}$. When $\omega_2 > |\Delta \omega_1|$,  the sideband offsets approach $\omega_2$ as $\epsilon \approx \omega_2 + {\Delta \omega_1}^2 / (2 \omega_2)$. The separation of the sidebands $2 \omega_2$ can be used to calibrate the RF field intensity. 

\subsection*{Synchronized oscillation under double dressing}

In the absence of the RF field, the CDD sequence shown in Fig.\ref{fig1}(b) reduces to a conventional Rabi measurement. For the NV ensemble, we observe rapidly decaying oscillations at 7.5 MHz (Fig.\ref{fig1}(f)). Spatial inhomogeneity in the MW amplitude produces a distribution of local Rabi frequencies, causing the ensemble oscillation to decay through dephasing. A numerical simulation using an MW-inhomogeneity parameter of $\Delta \omega_1/(2\pi)$ = 0.6 MHz reproduces the observed decay.(See the supplementary material for the details.)

Simultaneous application of the MW drive and a resonant RF field substantially prolongs the oscillations, as shown in Fig.\ref{fig1}(g). In these measurements, the RF phase is fixed at $\phi = 0$. The observed behavior is consistent with the central component predicted by the analytical expression for $w(t)$ (Eq.(\ref{w(t)})): the oscillation frequency is set by $\omega_{\mathrm{rf}}$, reducing the ensemble dephasing. The extended oscillation lifetime supports the interpretation that RF-induced dressing suppresses the effects of MW inhomogeneity. Analogous suppression of inhomogeneous broadening under the Rabi-resonance condition has previously been reported in spin ensembles\cite{Saiko2008,Fedaruk2009,Glenn2013}. 

\begin{figure}[t]
	\includegraphics[width=\columnwidth]{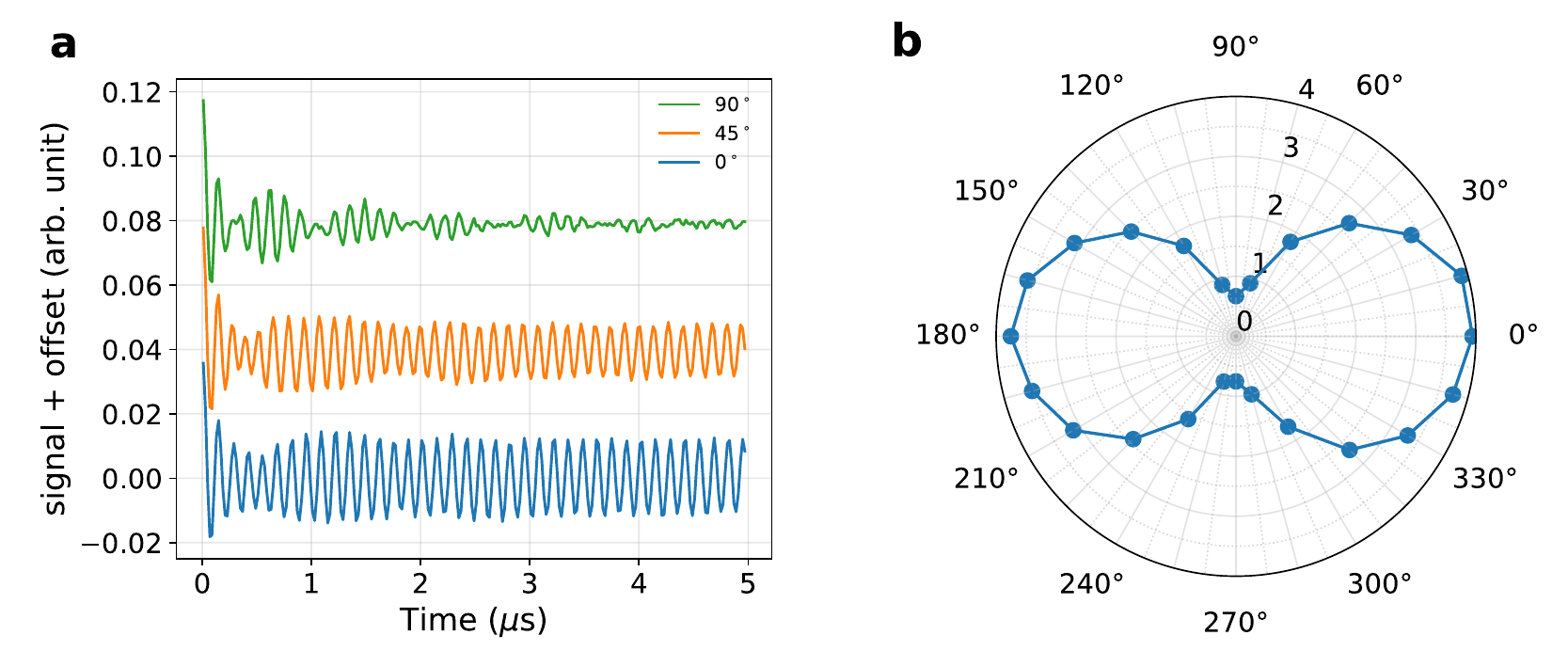}
	\caption{Phase-dependent spin oscillations and spectral response of doubly dressed NV spins. (a) Time-domain spin oscillations measured at different initial phases $\phi$ of the RF field. At $\phi$=0, the oscillations exhibit a pronounced long-lived synchronized component, whereas at $\phi$=$\pi$/2, the dynamics are dominated by amplitude-modulated oscillations associated with the sideband contributions. (b) Polar plot of the central FFT peak amplitude as a function of the initial RF phase, varied from 0° to 360°. The spectral amplitude exhibits a $\pi$-periodic dependence, with maxima near $\phi$=0 and $\pi$, and minima near $\phi$=$\pi$/2 and 3$\pi$/2.
		\label{fig3}}
\end{figure}

\subsection*{Dependence on RF amplitude and frequency}
The analytical expression for $w(t)$ was derived under resonant conditions and in the limit where the RF coupling exceeds the MW Rabi frequency spread. To examine the behavior beyond this limit, we measured the spin dynamics while varying the RF amplitude and frequency. Figure \ref{fig2}(a) shows the oscillations measured at different RF field amplitudes. At low amplitudes, the obtained traces differ little from the MW-only Rabi oscillations. As the RF amplitude increases, the long-lived synchronized component becomes more pronounced. This behavior is caused by the competition between RF-induced dressing and MW-amplitude inhomogeneity. When the RF coupling is weak compared with the Rabi-frequency spread, it cannot effectively suppress ensemble dephasing. Increasing the RF amplitude makes the effective-field directions in the second rotating frame more nearly aligned across the ensemble, enhancing the synchronized response. Across the RF amplitudes investigated, the early-time oscillations remain nearly unchanged. This observation can be understood by noting that the stronger MW drive governs the initial dynamics, while the weaker RF field modifies the evolution over a longer timescale.

Figure \ref{fig2}(d) shows the response as the RF frequency is detuned from the mean Rabi frequency. The long-lived synchronized component is most pronounced near resonance and weakens as the detuning increases. As shown in Fig.\ref{fig1}(e), in the second rotating frame, this detuning contributes to the effective field along the MW driving axis. When the detuning becomes large compared with the RF coupling, the RF field weakly modifies the MW-driven dynamics, and the measured response approaches the rapidly decaying MW-only oscillation. The reduced synchronized response therefore reflects off-resonant interaction between the RF field and the MW-dressed spins. In interpreting these measurements, we assume that the RF amplitude is approximately uniform over the sensing volume, consistent with the analytical model. The RF and MW fields are generated by separate coils and can therefore have different spatial profiles. Their relative homogeneity, however, depends on the coil geometries and the sensing volume. The spin behaviors represented in Fig.\ref{fig2} are highly consistent with our numerical simulations. (See the supplementary material for the details.)

\begin{figure}[t]
	\includegraphics[width=\columnwidth]{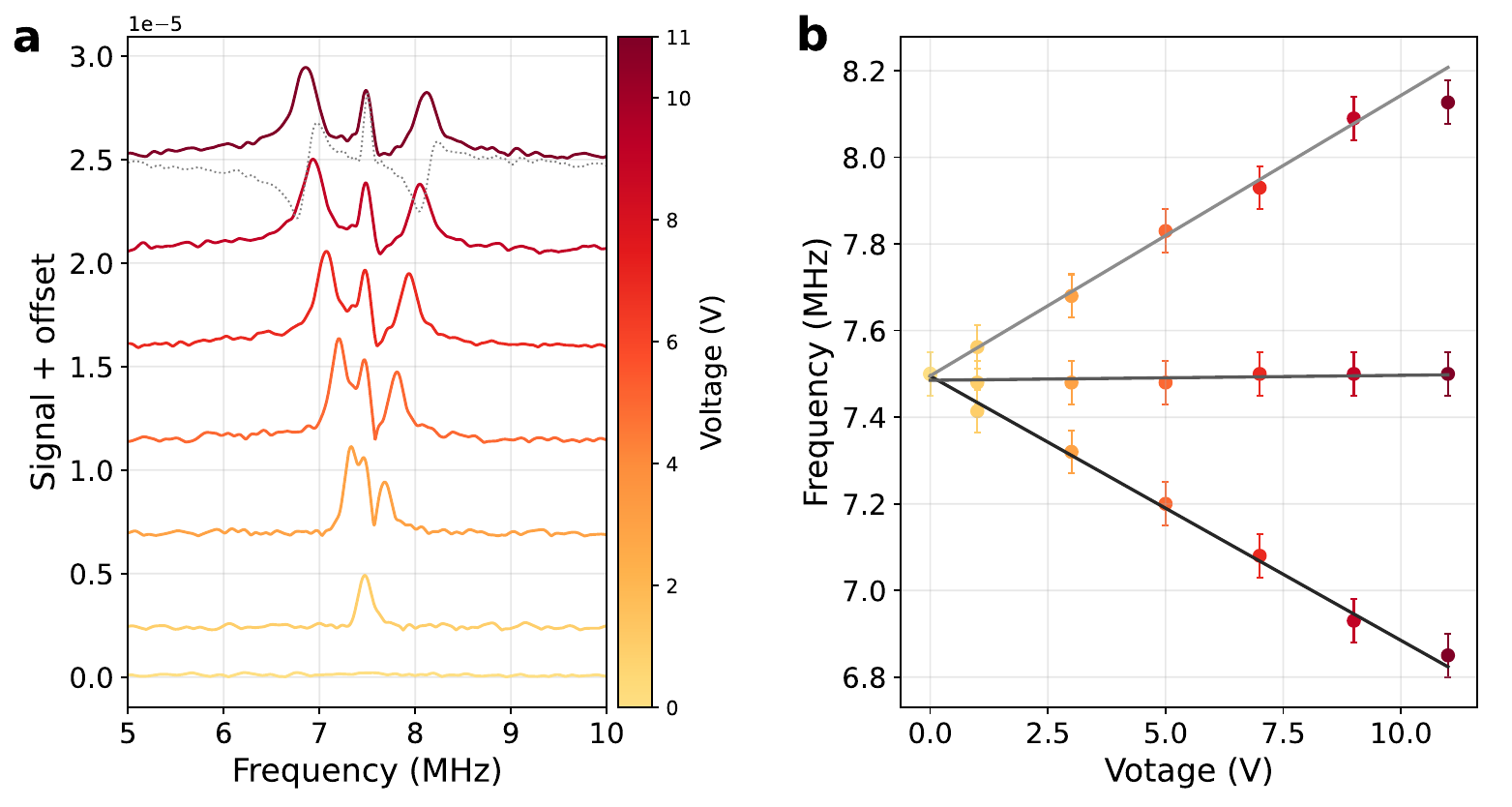}
	\caption{RF-amplitude-dependent spectral splitting of the Mollow-type triplet in doubly dressed NV spins. (a) FFT spectra of spin oscillations measured under simultaneous MW and RF driving at an initial RF phase of $\phi$=$\pi$/4, for different RF peak-to-peak drive voltages (V). The spectra exhibit a Mollow-type triplet consisting of a central peak near the RF frequency and two symmetrically displaced sidebands. The sideband splitting increases with increasing RF amplitude. (b) Extracted frequencies of the central peak and the two sidebands as a function of RF drive voltage. The central frequency remains approximately constant at 7.5 MHz, whereas the upper and lower sidebands shift in opposite directions with increasing RF amplitude. 
		\label{fig4}}
\end{figure}

 \subsection*{Phase-dependent spectral weights of the Mollow-type triplet}
We next investigate how the RF phase controls the spin dynamics under bichromatic driving. In the near-resonant limit, the analytical expression for $w(t)$ predicts that $\phi = 0$ selects only the central oscillation at $\omega_{\mathrm{rf}}$, which decays at the rate $\Gamma_{\parallel}$. By contrast, $\phi = \pi/2$ entails the two sidebands at $\omega_{\mathrm{rf}} \pm \epsilon$. 
These predictions are consistent with the results in Fig. 3(a). In particular, the trace obtained at $\phi = \pi/2$ exhibits clear amplitude modulation and a faster decay than the signal obtained at $\phi = 0$. This faster decay is caused by the larger transverse relaxation rate ($\Gamma_{\perp}$) in the regime, together with additional ensemble dephasing associated with the distribution of $\epsilon$.

To quantify the phase dependence, we varied $\phi$ from 0$^{\circ}$ to 360$^{\circ}$ in increments of 15$^{\circ}$ and extracted the central spectral peak from the fast Fourier transform (FFT) of each trace. Before calculating the FFT, we excluded the initial transient, during which the dynamics are dominated by the MW drive. Figure 3(b) shows the resulting phase dependence. The central peak is strongest at $\phi = 0$ and $\pi$ and weakest at $\phi = \pi/2$ and $3\pi/2$, demonstrating a $\pi$-periodic response. This periodicity follows directly from the central contribution, which can be expressed as $1/2\left[\cos(\omega_{\mathrm{rf}} t) + \cos(\omega_{\mathrm{rf}} t + 2 \phi) \right]$. The doubled phase dependence becomes explicit. Equivalently, increasing $\phi$ by $\pi$ reverses the signs of both factors and leaves their product unchanged. The observed $\pi$-periodic phase response is reproduced by our numerical simulations. (See the supplementary material for the details.)

At an intermediate phase of $\phi = \pi/4$, both the central component and the sidebands contribute to the signal. The measured oscillations consequently exhibit a modulated envelope, and their FFT spectrum contains three peaks. To investigate this triplet structure further, we varied the RF peak-to-peak drive voltage, V$_{\mathrm{pp}}$, while maintaining $\phi = \pi/4$, as shown in Fig. 4. The separation between the spectral peaks decreases as Vpp is reduced, consistent with the decrease in RF coupling strength. Each sideband is displaced from the central peak by $\epsilon$, and the separation between the two sidebands is approximately $2\omega_2$. The RF field intensities exploited in this study are calibrated from the slope of $2\omega_2$ variation as a function of the voltage.

The phase-dependent spin dynamics can be interpreted in the light of frequency-conversion. Under MW driving, the RF irradiation at $\omega_{\mathrm{rf}}$  with an initial phase of $\phi = \pi/2$  is fully converted to the sideband components in signal through the amplitude modulation. This phenomenon is analogous to double-sideband suppressed-carrier modulation, which is typically implemented using a mixer. Therefore, the dressed spin state under MW driving can be considered as a non-linear system, of which response is controlled with a parameter of $\phi $. 

\subsection*{Synchronized readout and RF sensitivity}

\begin{figure}[htbp]
	\includegraphics[width=\columnwidth]{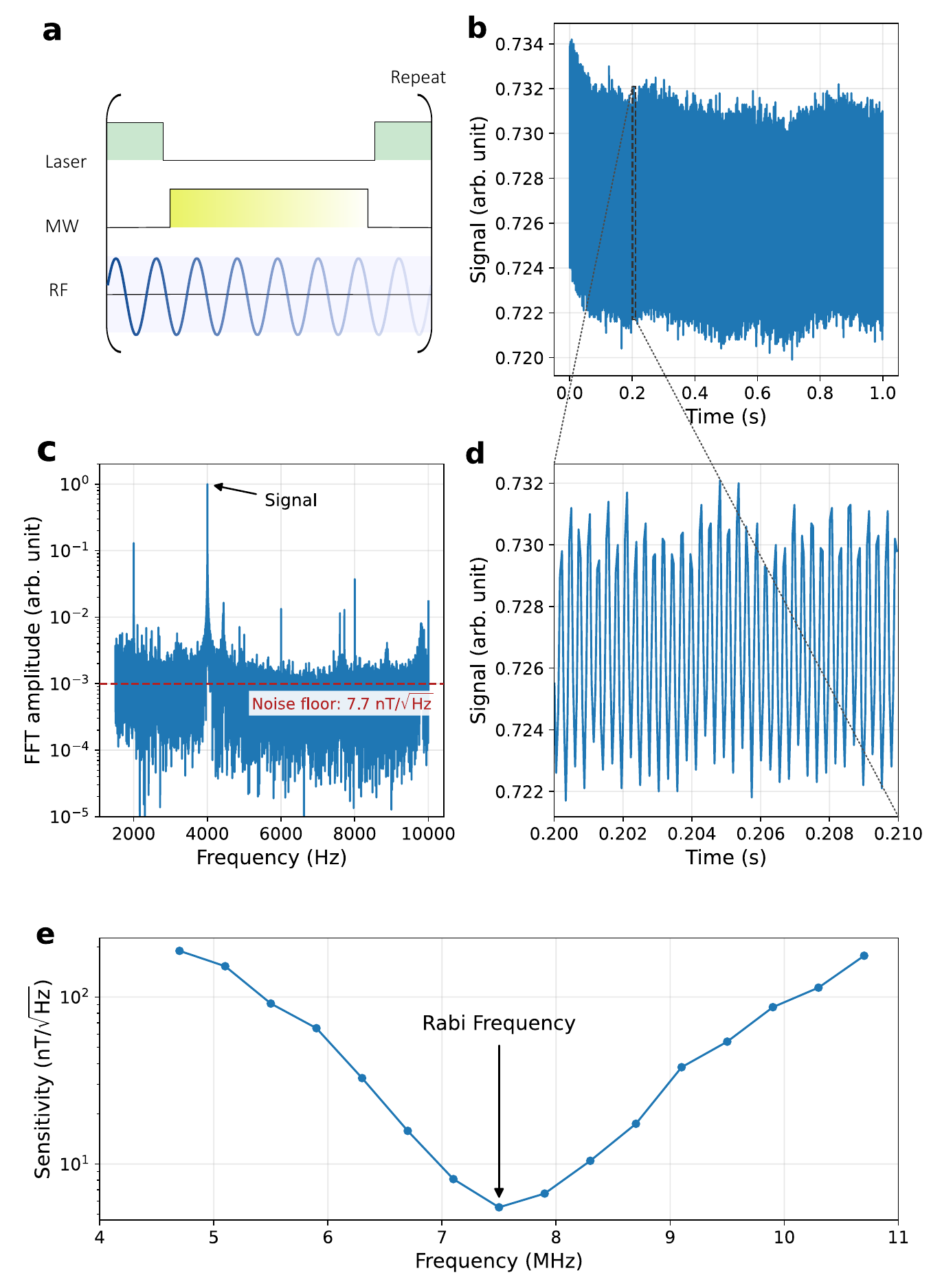}
	\caption{Synchronized readout of doubly dressed NV spins for RF magnetic-field sensing. (a) Pulse sequence for synchronized readout, consisting of repeated measurement blocks with optical initialization, simultaneous MW and RF excitation, and fluorescence readout. (b) Time-domain signal recorded over the full 1 sec acquisition interval using synchronized readout, with a MW pulse duration of 20 $\mu$s. (c) FFT spectrum of the measured time-domain signal, showing a dominant signal peak near 4 kHz. The red dashed line indicates the spectral noise level used to estimate the magnetic-field sensitivity, yielding a noise-equivalent field of approximately 7.7 nT/$\sqrt{\mathrm{Hz}}$. (d) Enlarged view of a 10 ms segment of the time-domain signal, showing the periodic oscillations recovered through synchronized readout. (e) Estimated RF magnetic-field sensitivity as a function of RF frequency. The highest sensitivity, is obtained near the MW Rabi frequency of 7.5 MHz, while the sensitivity decreases with increasing detuning from the Rabi resonance. 
		\label{fig5}}
\end{figure}

Synchronized, or sequential, readout (SR) consists of repeated measurement blocks, each comprising a sensing interval followed by optical readout and reinitialization. Phase-sensitive SR requires the measured signal to depend on the RF phase at the beginning of each sensing interval \cite{Ghimire2023}. The analytical expression for $w(t)$ predicts precisely this dependence for the synchronized oscillations of doubly dressed spins. For a fixed mw pulse duration $\tau$ and in the near-resonant limit $\epsilon \approx \omega_2$, the readout signal can be written as
\begin{eqnarray} 
w(\tau, \phi) & = & \frac{a + b \cos(\omega_2 \tau)}{4} \cos(\omega_{\mathrm{rf}} \tau) \nonumber \\ 
        &     & + \frac{a - b \cos(\omega_2 \tau) }{4} \cos(\omega_{\mathrm{rf}} \tau + 2 \phi),\label{signal_phase}
\end{eqnarray}
where $a = e^{-\Gamma_{\parallel} \tau}$ and $b = e^{-\Gamma_{\perp} \tau}$. The first term is independent of the initial RF phase, whereas the second term encodes its evolution between successive measurements. The dependence on $2 \phi$ gives a $\pi$-periodic response, satisfying $w(\tau, \phi) = w(\tau, \phi + \pi)$. 

The sensing duration $\tau$ determines the coefficient of the phase-dependent signal, given in Eq.(\ref{signal_phase}), as $C(\tau) = (a - b \cos(\omega_2 \tau))/4$.  If relaxation during the sensing interval is negligible, $a \approx b \approx 1$, and $C(\tau)$ reaches its maximum value of 1/2 when $\omega_2 \tau = (2n + 1)\pi$, where $n$ is a non-negative integer. 
Selecting $\tau$ in this way, however, requires prior knowledge of the RF field intensity and thus does not provide a fixed optimum for RF signals of unknown or varying amplitude. An alternative is to select a sensing duration at which the sideband contribution has substantially decayed while the central component remains measurable. The extra ensemble dephasing of the sidebands (Fig. 3(a)) becomes beneficial here. We measured the $C(\tau)$ curve by varying the $\tau$. (See the supplementary material for the details.) If $\tau$ is larger than 20 $\mu$s, the $\omega_2$ contribution to the amplitude modulation become negligible. The reduced dependence on $\omega_2$ is expected to accompany a linear response to RF amplitude as shown in Fig. 2(b). 

We implemented SR with a block duration of 50 $\mu$s, corresponding to a sampling rate of 20 kHz. Each measurement contained 20,000 blocks, giving a total acquisition time of 1 s. For the time-domain measurements, the MW sensing pulse duration was $\tau$ = 20 $\mu$s. Figure 5(b) shows the fluorescence signal acquired over the full measurement interval, and Fig. 5(d) presents a 10 ms segment. The Fourier spectrum in Fig. 5(c) contains a dominant peak at 4 kHz, together with additional harmonic peaks. The applied RF frequency is 2 kHz-detuned from 7.5 MHz. Thus, the observed peak at 4 kHz is due to the doubled phase dependence in $w(\tau, \phi)$. 

To estimate the noise-equivalent magnetic field, we applied a reference RF field with a calibrated RMS amplitude. The spectral noise level indicated by the red dashed line in Fig. 5(c). For 1 s, this procedure yields an estimated sensitivity of 7.7 nT/$\sqrt{\mathrm{Hz}}$. Figure 5(e) shows the frequency dependence of the estimated sensitivity. The lowest noise-equivalent field is obtained when the RF frequency matches the MW Rabi frequency, and the sensitivity deteriorates with increasing detuning. This behavior differs from that of conventional PDD protocols operating at their fundamental sensing resonance. For finite-duration $\pi$ pulses, increasing the sensing frequency reduces the free-evolution interval between successive pulses. As the target frequency approaches the Rabi frequency, this interval approaches zero and the conventional PDD sensing response is strongly suppressed. In the present protocol, sensing occurs during continuous MW driving, not requiring free-evolution intervals between $\pi$ pulses. The accessible frequency range is instead governed by the response of the driven spins to the RF field, allowing detection on both sides of the Rabi frequency.

\section*{Conclusion}

We demonstrate RF magnetometry using an ensemble of NV centers in diamond under simultaneous MW driving and longitudinal RF excitation. Our observations show that the spins under MW driving field can behave as a non-linear system in response to RF field, particularly when the RF frequency matches to the MW Rabi frequency. The doubly dressed spin dynamics exhibited long-lived oscillations synchronized with the RF field suppressing ensemble dephasing caused by MW inhomogeneity. The phase-dependent contributions of the central oscillation and its sidebands produced a $\pi$-periodic response, enabling synchronized readout over observation times beyond the spin coherence time. These results establish synchronized readout of doubly dressed NV spins as a complementary approach to conventional pulsed dynamical decoupling for RF magnetometry. 

\section*{Methods}

 \subsection*{Diamond Sample}
 The diamond sample (DNV B14) was purchased from Element Six and subsequently cut and polished by Applied Diamond, Inc., to obtain a final sample with lateral dimensions of 1 × 1 mm² and a thickness of 100 $\mu$m.

\subsection*{Experimental}

A static magnetic field of 5.6 mT is aligned along one of the four crystallographic NV axes in diamond. A continuous-wave 532 nm laser, modulated by an acousto-optic modulator (AOM; Gooch \& Housego, G\&H), is used for optical excitation of the NV centers. The resulting fluorescence is collected using a parabolic concentrator and directed onto a photodiode. The detected photocurrent is amplified by a transimpedance amplifier (TIA) and subsequently recorded using a data acquisition (DAQ) card(ATS 9626). The MW field is generated by a signal generator(SG384), while the MW pulse sequences controlled by an arbitrary waveform generator (AWG; DAx 12000). The RF field is generated by a function/arbitrary waveform generator(SDG 2042X, SIGLENT). Both MW and RF fields are delivered to the diamond sample through dedicated loops patterned on a printed circuit board (PCB). A programmable pulse generator (PBESR-PRO-500MHz) synchronizes the operation of the AWG, AOM, RF function generator, and MW source through RF switches, enabling precise control of the experimental pulse sequences. An external master clock (CG635, Stanford Research Systems) provides a common timing reference for the pulse generator, AWG, and RF source, ensuring synchronization of the experimental control signals. Further details of the experimental setup and measurement procedures are provided in our previous work \cite{Ghimire2023}.

\subsection*{Theoretical}

The dynamics of NV centers in the MW and RF bichromatic field is described by the master equation for the density matrix (for details, see \cite{Saiko2014,Saiko2010}). 

\subsection*{Rabi oscillations in an inhomogeneous MW field}
Under the resonant ($\omega _{\mathrm{mw}} =\omega _{0} $) MW excitation, the population difference of the NV centers in the homogeneous MW field can be written in the frame rotating with frequency $\omega _{\mathrm{mw}} $ as
\begin{align}
w_{\mathrm{mw}}(t)=\frac{1}{2} \cos (\omega _{1} t)\exp [-(\gamma _{\bot } +\gamma _{\parallel } )t/2],      \tag{5}
\end{align}

where $\gamma _{||} =T_{1}^{-1} $, $\gamma _{\bot } =T_{2}^{-1} $, $T_{1}^{} $ and $T_{2}^{} $ are the longitudinal and transverse (coherence) relaxation times of the bare qubit.

The decay of Rabi oscillations is often shortened by spatial inhomogeneity of the MW field amplitude in a bulk sample. In particular, this inhomogeneity can be approximated by the Gaussian function $g(\omega _{1} )=\frac{1}{\sqrt{2\pi } \sigma } \exp \left[-\frac{(\omega _{1} -\bar{\omega }_{1} )^{2} }{2\sigma ^{2} } \right]$, where $\bar{\omega }_{1} $is the mean value of the Rabi frequencies, $\sigma $ is the width of the distribution. Averaging over the MW amplitude distribution yields:

\begin{align}
\Av\{w_{\mathrm{mw}}(t)\}= {}&\int _{-\infty }^{\infty }d\omega _{1}  g(\omega _{1} )w_{\mathrm{mw}}(t)  \nonumber \\ 
 = &\frac{1}{2} \cos (\bar{\omega }_{1} t)\exp [-(\gamma _{\bot } +\gamma _{\parallel } )t/2]\exp (-\sigma ^{2} t^{2} /2), \tag{6}
\end{align}

The inhomogeneity of the MW field leads to an additional decay of Rabi oscillations. When $\sigma $ significantly exceeds $(\gamma _{\bot } +\gamma _{\parallel } )/2$, the decay rate is determined primarily by the MW inhomogeneity (see Fig. 1f).

\subsection*{Rabi oscillations under the MW and RF driving}
Using the theoretical approach from \cite{Saiko2014,Saiko2018}, we obtain at $\omega _{\mathrm{mw}} =\omega _{0} $ the following expression for the population difference of the NV qubit (at the initial moment the qubit was in an excited state):

\begin{align}
w(t)={}&\frac{1}{2}\sin^{2}\xi\cos\phi\cos(\omega _{\mathrm{rf}}t+\phi)\,e^{-\Gamma_{\parallel}t} \nonumber\\
   &+\frac{1}{4}\Big\{\sin\phi\Big[(1+\cos\xi)\sin\big((\omega _{\mathrm{rf}}+\varepsilon)t+\phi\big) \nonumber\\
   &+(1-\cos\xi)\sin\big((\omega _{\mathrm{rf}}-\varepsilon)t+\phi\big)\Big]\quad+ \nonumber\\
   &\cos\phi\cos\xi\Big[(1+\cos\xi)\cos\big((\omega _{\mathrm{rf}}+\varepsilon)t+\phi\big) \nonumber\\
   &-(1-\cos\xi)\cos\big((\omega _{\mathrm{rf}}-\varepsilon)t+\phi\big)\Big]\Big\}e^{-\Gamma_{\perp}t},   \tag{7}
\end{align}

where $\varepsilon =[\delta ^{2} +\omega _{2}^{2} ]^{{1\mathord{\left/ {\vphantom {1 2}} \right. \kern-\nulldelimiterspace} 2} } $, $\delta =\omega _{1} -\omega _{\mathrm{rf}} +\Delta _{BS} $, $\Delta _{BS} \approx \omega _{2}^{2} /4\omega _{\mathrm{rf}} $ is the Bloch-Siegert-like shift, $\sin \xi =-\omega _{2} /\varepsilon $, $\cos \xi =\delta /\varepsilon $, $\Gamma _{||} =\gamma _{||} +(\gamma _{\bot } -\gamma _{||} )f(\xi )$ and $\Gamma _{\bot } =\gamma _{\bot } -\frac{1}{2} (\gamma _{\bot } -\gamma _{||} )f(\xi )$ are the dressed relaxation rates, and $f(\xi )=1-\frac{1}{2} \sin ^{2} \xi $. 

It follows from Eq. (7) that in the rotating frame the Rabi oscillations occur at frequencies $\omega _{\mathrm{rf}} $ and $\omega _{\mathrm{rf}} \pm \varepsilon $, i.e., a Mollow-like triplet is formed. These oscillations result from the allowed quantum multiphoton transitions between doubly dressed states in the bichromatic field \cite{Saiko2014,Saiko2010}.

When the MW field is inhomogeneous, averaging Eq. (7) over on inhomogeneous distribution $g(\omega _{1} )$ at $\omega _{2} \gg\sigma $ and $\omega _{\mathrm{rf}} =\bar{\omega }_{1} $ leads for $\phi =0$ to the approximate expression 
\begin{equation}
Av\left\{w(t)\right\}\sim \cos (\omega _{\mathrm{rf}} t)\exp [-(\gamma _{\bot } +\gamma _{\parallel } )t/2],   \tag{8}
\end{equation}
Thus, dressing of the NV qubit by the resonant ($\omega _{\mathrm{rf}} =\bar{\omega }_{1} $) RF field suppresses the damping of oscillations caused by an inhomogeneous distribution of $\omega _{1} $, and their decay is determined only by the relaxation times of $T_{2}^{} $ and $T_{1}^{} $. In this case, at $\omega _{2} \gg\sigma $ Eq. (7) reduces to Eq. (3) and can be used for different values of $\phi $. 

All theoretical curves were calculated in Wolfram Mathematica 12 by evaluating the closed-form expressions for the population difference on a uniform time grid (step 2--5 ns). The average over the inhomogeneous MW amplitude was replaced by a discrete sum over a $\pm 3\sigma $\textit{ }window of the Gaussian distribution (99\textit{.}7\% of its weight) sampled with 1001 points, which reproduces the closed form of Eq. (6) and allows the same averaging to be applied to Eq. (7) without further approximations.

\begin{acknowledgments}
This work was supported by a grant (NP2023-0115) from Korea Research Institute of Standards and Science, Institute of Information and communications Technology Planning \& Evaluation (IITP) grants funded by the Korea government (MSIT) (2022-0-01026, RS-2023-00230717).
\end{acknowledgments}

\bibliography{reference}

\end{document}